# Multiskilling Training and Staffing Responses to Automation

## Evidence from the Korean Workplace Panel Survey, 2015–2023

Jiseon Heo

Women Economic Research Institute, Women Enterprise Supporting Center
Seoul, Republic of Korea

### Abstract

Do establishments that train workers for multiple tasks respond differently to automation? I link each of 9,760 establishment-year observations in the Korean Workplace Panel Survey for 2017–2023 to the preceding survey wave. Establishments with prior multiskilling training report additional automation more often than those without it. Most of the difference comes from cases in which existing workers take charge of automated tasks or move to other tasks. The adjusted probability of reporting automation together with either response is 8.90 percentage points higher with prior training (95% confidence interval, 6.49 to 11.30). For automation accompanied by headcount reduction, the difference is −0.27 points (−0.88 to 0.34). Among the 1,084 reports of automation, the adjusted share citing headcount reduction is 7.20 points lower with prior training. This gap narrows when the model includes training in the outcome wave. Annual direct employment remains stable or rises in 42 of the 107 cases reporting headcount reduction. The lower share of reductions among automation reports does not imply fewer reduction reports overall or establish that training protects jobs.

**Correspondence** Jiseon Heo hjs220@naver.com

**ORCID** 0009-0007-3747-1649

# 1. Introduction

Automation changes the tasks workers perform, but establishments still face choices about how to use their existing workforce. Workers may take charge of automated tasks, move to other work, or leave the establishment. These responses matter for the costs of adjustment borne by workers and employers. Task-based accounts of technological change emphasize both labor displacement and the creation or expansion of tasks that use human capabilities (Autor, 2015; Acemoglu and Restrepo, 2019). Understanding workforce adjustment therefore requires evidence on staffing responses as well as on changes in total employment.

Multiskilling training prepares workers to perform tasks beyond their current assignments. It may expand the options available when some tasks are automated, making the use of existing workers easier. This is relevant to decisions about investment in workforce skills, but training is also part of a broader approach to employment. Establishments that favor internal careers may both train workers and avoid headcount reduction. Whether training precedes the reported response is informative, although timing alone cannot separate these explanations.

Existing evidence connects training to worker mobility during technological change (Battisti et al., 2023) and shows that task substitution and changes in jobs need not coincide (Bonney et al., 2024). I bring these questions together at the establishment level. The Korean Workplace Panel Survey (WPS) records a main staffing response to additional automation, a formal multiskilling-training practice in the preceding wave, and annual direct-employment counts. These measures allow a comparison of how establishments say they used their workforce, without treating every automation report as a job loss.

I link adjacent WPS waves to obtain 9,760 establishment-year observations from 3,149 establishments in 2017–2023. Prior training is associated with a 9.06-percentage-point higher probability of reporting additional automation. Most of this gap reflects reports in which existing workers took charge of automated tasks or moved to other tasks. The adjusted difference for this joint outcome is +8.90 points. The difference for automation accompanied by headcount reduction is −0.27 points, with an interval spanning zero. Among the 1,084 automation reports, however, the adjusted reduction share is 7.20 points lower with prior training. Examining both denominators shows why a lower conditional reduction share need not imply fewer reduction reports across all linked observations.

I compare establishments with and without prior training on two dimensions. How often do they report automation together with each staffing response? When they report automation, which response do they select? Comparing these reports with annual employment counts reveals a further distinction. In 42 of the 107 cases reporting headcount reduction, annual direct employment was stable or rising. Reported adjustment and net employment thus provide complementary information. Timing comparisons and omitted-variable sensitivity checks assess the conditional training association, leaving unresolved whether it reflects training itself, persistent management practices, or concurrent adjustment.

# 2. Literature Review and Analytical Perspective

## 2.1 Technological Change and the Use of Existing Workers

Acemoglu and Restrepo (2019) distinguish between the displacement of labor by automation and the reinstatement of labor in new tasks. Autor (2015) emphasizes that automation can complement workers in some tasks and expand output. In a U.S. business survey, firms using AI reported replacing tasks more often than changing employment levels because of AI (Bonney et al., 2024). The WPS covers process automation more broadly and records how establishments report adjusting staffing.

Using linked German employer–employee data, Battisti et al. (2023) relate the share of apprenticeship training before technological and organizational change to subsequent moves into occupations that rely on abstract tasks. The WPS records each establishment’s main staffing response. It does not track individual workers’ moves.

## 2.2 Multiskilling Training and Staffing Responses

Multiskilling training broadens the tasks workers can perform, whereas training within an existing job can deepen a narrower set of skills. For example, workers trained in inspection may be able to take on that work after a production task is automated. Such flexibility could reduce an establishment’s reliance on headcount reduction.

Establishments can also assign existing workers to operate the new equipment. The options depend on the technology, training, and workers’ skills. Waldman-Brown (2020) documents both responses among small and medium-sized manufacturing enterprises (SMEs) in Ohio. Gobena, Kaulio, and Wiggberg (2026) link reskilling capability to workforce reallocation in qualitative evidence. The WPS indicator records whether one specific training practice was used.

Establishments with well-developed internal labor markets may both offer multiskilling training and favor keeping existing workers. Demand expectations, hiring difficulties, and automation plans may also shape both decisions. In Korea, Lim (2021) examines whether education and training moderate the relationship between digitalization and non-regular employment among production workers. Brunello et al. (2026) study a different margin, the relationship between advanced digital technology adoption and subsequent training expenditure per worker. Firms choose both training and adoption.

If multiskilling expands adjustment options, establishments with training may report existing-worker use more often among their automation responses. Flexibility may also make automation feasible in more settings. A lower reduction share conditional on automation can therefore coexist with a similar frequency of automation and reduction in the full linked sample. Persistent employment preferences or different automation plans could produce the same pattern. To distinguish the two comparisons, I examine both the frequency of each joint report in the full sample and the mix of staffing responses among establishments that report automation.

## 2.3 Evidence from Korea

Korean studies link automation to work organization (Nho, 2013), occupational workloads (Ok and Park, 2022), and the performance of firms with high-involvement work systems (Koo et al., 2025). Korea Labor Institute studies describe establishments’ reported staffing responses (No et al., 2019; Lee et al., 2024). Ahn (2026) relates low-skilled immigrant labor supply to additional automation in the WPS. I relate prior training to joint reports of automation and staffing responses, examine the conditional response mix, and compare responses with annual changes in direct employment.

# 3. Data and Variables

## 3.1 Data and Sample Construction

I use reference years 2015–2023 from the integrated Waves 1–10 file of the Korea Labor Institute’s WPS. The biennial survey covers employment, human resource management, work organization, and labor–management relations. The survey uses a size threshold for its general establishment sample. Establishments can change size, and the survey can add new samples over time (Korea Labor Institute, 2026a). The linked analytic sample therefore differs from a representative cross-section of all Korean establishments or legally defined SMEs.

I link records with the same establishment identifier exactly two reference years apart. Earlier observations do not substitute for a missing adjacent wave. Outcomes are observed in 2017, 2019, 2021, and 2023; 2015 provides the first prior-wave covariates. Throughout the paper, years refer to survey reference years unless interview timing is specified.

The 2015–2023 data contain 14,039 establishment-year observations, including 10,608 in the outcome years. Table 1 shows how linkage affects the two samples. Of the 10,608 observations, 9,760 from 3,149 establishments have a valid response to the automation question (DQ2004) and complete prior-wave covariates. These form the full linked sample. Of the 1,209 reports of additional automation, 125 lack a match exactly two years earlier. The remaining 1,084 reports from 563 establishments form the conditional sample (P1). All have valid staffing responses and prior covariates. The survey skips the staffing question (DQ2005) when an establishment reports no additional automation.

**Table 1. Construction of the Full Linked and Conditional Samples**

| Sample construction | All | Reporting additional automation |
| --- | --- | --- |
| Observations in outcome years, 2017–2023 | 10,608 | 1,209 |
| **Linked observations with complete covariates** | **9,760** | **1,084** |
| Unique establishments after linkage | 3,149 | 563 |

| Conditional sample (P1) by year | 2017 | 2019 | 2021 | 2023 |
| --- | --- | --- | --- | --- |
| Observations | 337 | 270 | 256 | 221 |

*Note.* All counts are unweighted. The 14,039 observations for 2015–2023 include the 2015 baseline wave. Linkage requires a match to the same establishment two years earlier, a valid automation response, and complete prior covariates. P1 comprises the linked observations that report additional automation and a valid staffing response.

P1 includes 58 observations with missing current-year cross-sectional weights. I compare unweighted and weighted estimates on the same 1,026 observations with positive weights, separating sample restriction from weighting. These weights describe cross-sectional representation, rather than panel retention or selection into additional automation.

## 3.2 Automation, Staffing Responses, and Multiskilling Training

DQ2004 asks whether any part of the production or service-delivery process was newly automated during the reference year. I call this additional automation. The item can cover further automation at an already automated establishment; it does not identify first adoption, all changes since the preceding wave, or a particular technology such as robots or generative AI.

The follow-up item DQ2005 asks respondents to select one main staffing response. Respondents indicate whether most existing workers take charge of the automated tasks, most workers in the affected tasks move to other work, the establishment reduces headcount, or it takes another action. These four categories are unordered. The reduction category records a reported response rather than a count of workers or a layoff rate.

For the full linked sample, I define five mutually exclusive states: no additional automation, or additional automation with each of the four responses. A joint-outcome indicator equals one only when automation and the specified response are both reported. It equals zero otherwise, including when DQ2005 is skipped because there is no additional automation. Zero therefore means absence of that joint report, not absence of layoffs. The existing-worker-use aggregate combines taking charge of automated tasks and redeployment.

Prior-wave DQ2009 records whether formal multiskilling training was provided, coded one for yes and zero for no. The survey defines multiskilling as training workers for tasks other than their own. Its default reference group is the occupation with the largest number of regular employees (Majority_Occ; Korea Labor Institute, 2026b). The indicator records provision, rather than individual participation, training quality, or whether workers affected by automation were trained. The supplementary measure EQ1007 equals one for training beyond statutory requirements and zero for statutory training only or no training. It has a broader reference group and can overlap with DQ2009.

P1 includes outcome-year indicators and prior-wave controls for establishment size, age, public-sector status, industry, organizational type, union status, automation share, and majority occupation. I measure size as the logarithm of the sum of direct employment and the number of daily workers. Age enters as $\log(\text{age} + 1)$. Categorical controls comprise 10 industry groups; single establishments, headquarters, or branches; unionized, non-union, or dormant-union status; five automation-share groups; and seven majority occupations. The main model uses prior-wave organizational characteristics rather than their outcome-wave values. Table 2 summarizes the definitions and coding of the key variables.

**Table 2. Measurement of Key Variables**

| Variable | Item and coding | Scope |
| --- | --- | --- |
| Current-year additional automation | “Yes” response to DQ2004 | Additional automation during the reference year |
| Main staffing response | Four categories of DQ2005 | Single response, unordered |
| Prior multiskilling training | DQ2009 yes = 1, no = 0 | Formal provision for the majority regular-employee occupation |
| Prior size | log(EPQ1011 + EPQ9038) | Direct employment and number of daily workers |
| Prior age | log(1 + w_age) | Valid age range 1–250 years |
| Prior organizational characteristics | Industry, organizational type, union, public sector | Categorical indicators |
| Prior work characteristics | Automation share (5 categories), majority occupation (7 categories) | Categorical indicators |
| Annual direct-employment change | Comparison of EPQ1011 and EPQ1001 in the same survey | Post hoc outcome distinct from the main analysis |

*Note.* $t$ is the outcome reference year and the prior wave is $t - 2$. Public sector is sep = 5; union status distinguishes unionized, non-union, and dormant union based on MQ1001. See Section S3 of the Online Supplement appended to this paper. Source: Korea Labor Institute, integrated questionnaire and codebook V1.91.

### 3.3 Characteristics of the Conditional Sample

Table 3 reports descriptive statistics for P1. Of the 1,084 observations, 377 record training in the prior wave (34.78 percent). Mean prior-wave employment is 389.93 workers, compared with a median of 135; mean establishment age is 28.27 years. These are unweighted statistics for establishment-year observations, so an establishment can contribute more than once.

**Table 3. Descriptive Statistics for the Main Sample**

| Variable | Mean | Standard deviation | Median |
| --- | --- | --- | --- |
| Prior number of workers (persons) | 389.93 | 853.13 | 135.00 |
| Prior establishment age (years) | 28.27 | 15.41 | 26.00 |
| Prior size (log) | 5.05 | 1.25 | 4.91 |
| Prior age (transformed) | 3.23 | 0.59 | 3.30 |
| Prior multiskilling training (0 or 1) | 0.35 | 0.48 | 0.00 |
| Prior public sector (0 or 1) | 0.06 | 0.23 | 0.00 |

*Note.* The number of observations is 1,084 for all rows. Standard deviations are sample standard deviations and all statistics are unweighted. Means of binary variables are shares. The transformed age is $\log(1 + \text{age})$. Repeated observations of the same establishment are included.

Table 4 presents the distribution of reported staffing responses by prior training status. The reported main responses are taking charge of automated tasks in 590 observations (54.43 percent), redeployment in 348 (32.10 percent), headcount reduction in 107 (9.87 percent), and other responses in 39 (3.60 percent). The unadjusted share reporting headcount reduction is 12.59 percent without prior training and 4.77 percent with it. All four categories enter the analysis.

**Table 4. Staffing Responses by Prior Training Status**

| Response | Total | No training | Training |
| --- | --- | --- | --- |
| Take charge of automated tasks | 590 (54.43) | 375 (53.04) | 215 (57.03) |
| Redeployment to other tasks | 348 (32.10) | 219 (30.98) | 129 (34.22) |
| Headcount reduction | 107 (9.87) | 89 (12.59) | 18 (4.77) |
| Other | 39 (3.60) | 24 (3.39) | 15 (3.98) |
| **Total** | **1,084 (100.00)** | **707 (100.00)** | **377 (100.00)** |

*Note.* Numbers of observations, with within-column percentages in parentheses. Training refers to provision in the survey reference year exactly two years earlier. This table presents unadjusted descriptive statistics.

## 4. Methods

### 4.1 Models for Joint Reports and Conditional Staffing Responses

I first estimate linear probability models for the five joint states in the full linked sample, using prior training, the same prior covariate definitions as P1, and outcome-year indicators. I also report any additional automation and the existing-worker-use aggregate. These overlapping summaries describe the same distribution, rather than independent findings. Estimates are unweighted probability differences. The full-sample models use establishment-clustered CR1 covariance and individual $t$ intervals with 3,148 degrees of freedom. Table S14 additionally reports Holm adjustment across the five states, separately from the original conditional tests.

Within the 1,084-observation automation sample, P1 estimates four linear probability models, each with an indicator for one staffing response as the outcome and the same covariates. Let $R$ denote the response of establishment $i$ in reference year $t$, $T$ prior multiskilling training, and $X$ the vector of prior-wave controls. For each response $k$, I estimate

$$\mathbf{1}(R_{it} = k) = \alpha_k + \beta_k T_{i,t-2} + X'_{i,t-2} \gamma_k + \delta_{kt} + u_{kit}. \tag{1}$$

Here $\delta_{kt}$ denotes the outcome-year effect for response $k$ in year $t$. The training coefficient $\beta_k$ measures the adjusted probability difference for response $k$ in percentage points. With the same sample, covariates, and weights, the non-intercept coefficients sum to zero across the four equations. A negative coefficient for headcount reduction implies an offsetting increase elsewhere but does not identify which responses account for it.

P1 does not include establishment fixed effects. Within-establishment variation is limited. Among the 322 establishments that report automation more than once, 84 vary in prior training status and 14 vary in both prior training status and the reported staffing response.

For P1, inference uses establishment-clustered CR1 covariance and $t$ intervals with $G - 1$ degrees of freedom, where $G$ is the number of establishments. An $F$ test of the three non-redundant training coefficients uses their cross-equation covariance. For each response I report an individual 95 percent interval, a raw $p$-value, and a Holm-adjusted $p$-value across the four categories. The main category-specific significance assessment requires both the joint and Holm-adjusted tests to pass the 5 percent threshold. This adjustment is confined to each four-category model.

The full-sample models compare the frequency of joint reports among all linked observations with complete covariates. P1 compares staffing responses conditional on additional automation. Neither comparison identifies a causal effect of training. I developed the framework for joint outcomes and the full-sample analysis after estimating P1. These extensions were exploratory and were not preregistered. The P1 sample, covariates, and tests remain unchanged.

## 4.2 Checks on Sample, Weights, and Functional Form

I compare P1 with four specifications. S1 uses the positive-weight sample without weights; S2 applies cross-sectional weights to that same sample. S3 requires the prior interview to precede the start of the outcome reference year, reducing retrospective timing overlap. S4 requires the same majority occupation in the prior and current waves. These restrictions check sensitivity to sample and measurement choices. S3 still permits anticipation, while S4 can condition on an occupational composition affected by automation.

To assess the linear model’s fitted probabilities, I examine a multinomial logit using the same sample and covariates. A numerical check detects separation, indicating that the unpenalized multinomial logit has no finite joint maximum-likelihood solution. I therefore retain the four categories and all controls and use $L_2$-penalized multinomial logit as a supplementary functional-form check, with inverse penalty strength $C$ fixed at 0.1, 1, and 10.

The penalized models leave intercepts unpenalized and standardize slope covariates using main-sample means and standard deviations. I set training first to one and then to zero and average the difference in predicted probabilities over the observed covariates. Establishment-level resampling retains each establishment’s history and yields 999 bootstrap replications. I report percentile intervals for individual contrasts and simultaneous intervals across the four categories within each penalty setting. These intervals do not reflect uncertainty from the choice of penalty or specification.

### 4.3 Measuring Annual Changes in Direct Employment

I calculate annual changes in direct employment from headcounts reported in the same outcome-year survey. EPQ1001 records employment at the end of the previous year, and EPQ1011 records employment at the end of the current year. These items cover one year, although survey waves are two years apart. I measure both the incidence of a decline and the symmetric growth rate of direct employment. Let $L_{it}$ denote year-end direct employment at establishment $i$ in year $t$. The growth rate in percent is

$$g_{it} = 200 \times (L_{it} - L_{i,t-1}) / (L_{it} + L_{i,t-1}). \tag{2}$$

I use EPQ1001 and EPQ1011 as reported, without adding the separately recorded daily-worker count to either headcount. Hires minus separations provide an internal accounting check. The involuntary-separation measure includes exits other than dismissals and cannot isolate automation-induced layoffs. Supplementary regressions relate prior training to annual employment decline and symmetric growth using the P1 controls, with Holm adjustment across these two outcomes.

Some employment figures can cover a firm or organization rather than a single establishment. I repeat the comparison on 969 observations after excluding public-sector establishments and selected industries with reporting exceptions in the outcome year (Table 8). The public-sector indicator and one industry indicator are constant in the restricted sample, so I omit them from these regressions.

### 4.4 Supplementary Comparisons

The broader training comparison adds prior-wave EQ1007 to P1 using the same 1,084 observations. Inference follows the four-category framework, with separate Holm adjustments for the two training indicators. I also calculate an exploratory contrast that adds the coefficients for taking charge of automated tasks and redeployment. Its variance includes their cross-equation covariance; its interval and test are individual, not part of the original four-test Holm family.

Timing diagnostics compare prior, outcome-wave, and next-wave training on matched samples, including direct tests of coefficient differences. I assess a coarse automation-scope explanation using changes in DQ2003’s five automation-share categories. These changes are two-wave stock comparisons, not a measure of reference-year investment intensity. I report their association with prior training and a diagnostic model adding indicators for a lower or higher category to P1.

I supplement CR1 inference with a restricted wild cluster bootstrap (MacKinnon et al., 2023) and assess omitted-variable sensitivity using the partial-$R^2$ framework of Cinelli and Hazlett (2020). For the latter, I resample establishments with replacement 9,999 times and recompute the coefficient and bias adjustment in each draw. I then find the equal-strength partial-$R^2$ value at which the upper endpoint of a pointwise 95 percent percentile interval reaches zero. The supplement gives the sensitivity formula and implementation. I conducted these checks after examining the main results.

# 5. Results

## 5.1 Joint Reports in the Full Linked Sample

Additional automation is reported in 19.76 percent of observations with prior training and 9.00 percent without it. The raw difference of 10.75 percentage points falls to 9.06 points after adjustment (95 percent confidence interval [6.58, 11.54], Table 5). In 18.03 percent of observations with prior training (344/1,908), establishments report automation and identify taking charge of automated tasks or redeployment as the main response. The corresponding share without prior training is 7.56 percent (594/7,852). The adjusted difference is +8.90 points [6.49, 11.30].

**Table 5. Automation and Joint Staffing Reports by Prior Multiskilling Status**

| Report | No prior training | Prior training | Raw difference [95% CI] | Adjusted difference [95% CI] |
| --- | --- | --- | --- | --- |
| Any additional automation | 707 / 7,852 (9.00%) | 377 / 1,908 (19.76%) | +10.75 [8.21, 13.30] | +9.06 [6.58, 11.54] |
| Automation + existing-worker use | 594 / 7,852 (7.56%) | 344 / 1,908 (18.03%) | +10.46 [8.00, 12.93] | +8.90 [6.49, 11.30] |
| Automation + headcount reduction | 89 / 7,852 (1.13%) | 18 / 1,908 (0.94%) | −0.19 [−0.82, 0.44] | −0.27 [−0.88, 0.34] |

*Note.* Unweighted observations and group percentages; differences and individual confidence intervals are in percentage points. N = 9,760; establishments = 3,149. Differences are calculated before rounding. Existing-worker use combines two possible main responses, taking charge of automated tasks and redeployment. The last two rows are joint reports of additional automation and the specified main response, not verified absence or presence of layoffs. A zero includes no additional-automation report. The rows overlap and are not independent findings. Adjusted models use P1 prior covariate definitions and outcome-year indicators. CR1 covariance clusters by establishment; $t$ intervals use 3,148 degrees of freedom. Intervals are not simultaneous. Table S14 gives all five exclusive states and a separate Holm adjustment. All 1,084 automation reports here enter P1; 125 other automation reports lack an exact two-year prior match and are excluded from both samples. DQ2004 measures additional automation during the reference year, not first adoption.

Automation accompanied by a headcount-reduction response is reported in 0.94 percent of trained observations (18/1,908) and 1.13 percent of untrained observations (89/7,852). The adjusted difference is −0.27 points [−0.88, 0.34]. This interval does not establish equal rates. Among the staffing responses, use of existing workers accounts for most of the gap in automation reports. Table S6 gives the frequencies of all five states, and Table S14 reports the raw and adjusted differences.

The conditional reduction shares below use only automation reports as their denominators. For each training group, that share equals the joint automation-and-reduction frequency divided by the automation frequency. A larger automation denominator can therefore coexist with a lower conditional reduction share even when the joint reduction frequencies are similar. This is an accounting identity, not a causal decomposition. Selecting existing-worker use as the main response also does not rule out other simultaneous staffing changes.

## 5.2 Staffing Responses Conditional on Automation

In P1, the joint test yields $F(3, 562) = 4.156$, $p = 0.0063$. Prior training is associated with a 7.20-percentage-point lower probability of reporting headcount reduction, with an individual 95 percent interval of [−11.22, −3.19] and a Holm-adjusted $p$-value of 0.0018 (Table 6). Table S1 reports all P1 coefficients.

**Table 6. Prior Multiskilling Training and Staffing Responses Conditional on Automation**

| Response | Coefficient | Standard error | Individual 95% interval | Raw p-value | Holm p-value |
|---|---|---|---|---|---|
| Take charge of automated tasks | 3.76 | 4.04 | [−4.17, 11.69] | 0.3517 | 1.0000 |
| Redeployment to other tasks | 3.02 | 3.93 | [−4.71, 10.74] | 0.4434 | 1.0000 |
| Headcount reduction | −7.20 | 2.04 | [−11.22, −3.19] | 0.0005 | 0.0018 |
| Other | 0.42 | 1.31 | [−2.14, 2.99] | 0.7460 | 1.0000 |

*Note.* Coefficients, standard errors, and intervals are in percentage points. P1 uses 1,084 observations from 563 establishments and includes the prior-wave controls and outcome-year indicators specified in the text. Establishment-level CR1 covariance and a $t$ approximation with 562 degrees of freedom are used. Intervals are individual intervals, not Holm simultaneous intervals. Joint $F(3, 562) = 4.156$, $p = 0.0063$.

The coefficients for redeployment, taking charge of automated tasks, and other responses are +3.02, +3.76, and +0.42 percentage points, respectively. Their confidence intervals include zero (Figure 1).

**Figure 1. Association between Prior Multiskilling Training and the Four Response Categories**

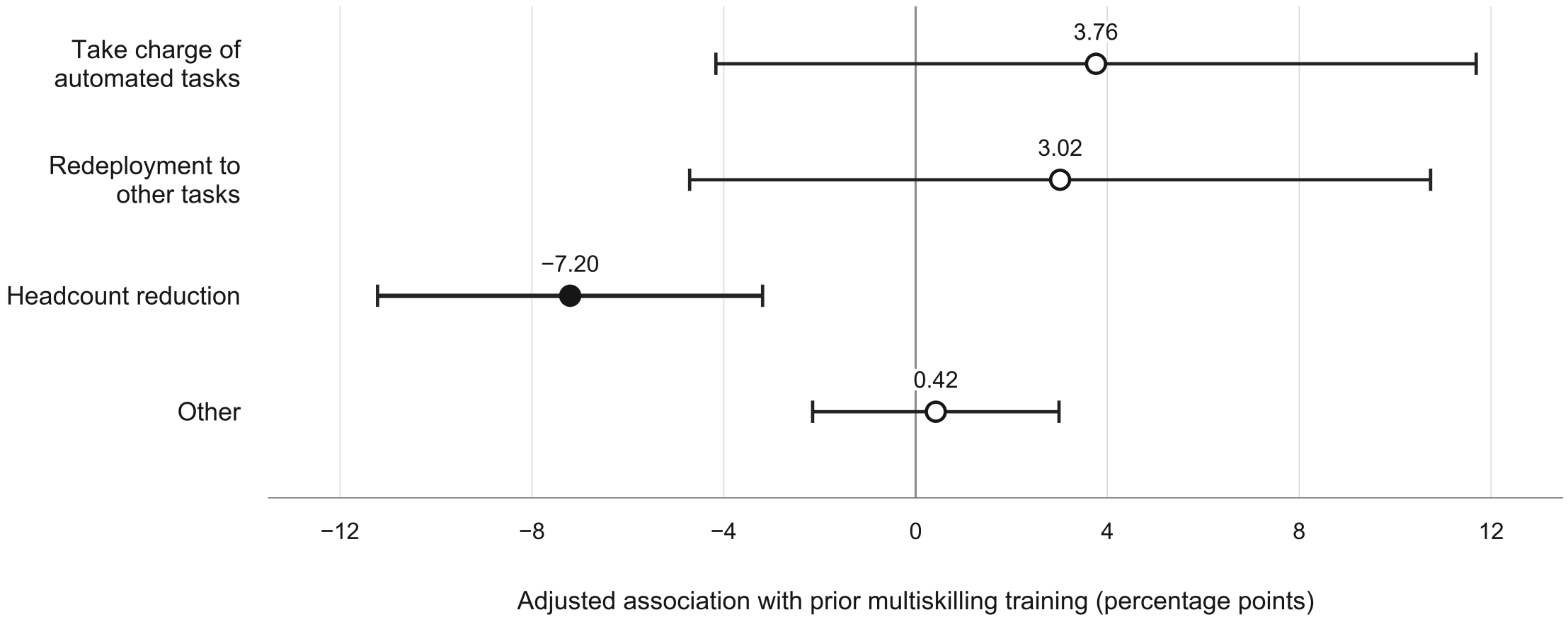

*Note.* The sample comprises establishments reporting additional automation. Points show P1 coefficients and bars show individual 95 percent confidence intervals. The filled marker denotes a Holm-adjusted $p$-value below 0.05 in P1.

As an exploratory summary of the same response distribution, combining taking charge of automated tasks and redeployment gives +6.78 points (95 percent interval [2.07, 11.49], $p = 0.0048$, Table S10). This aggregate contrast describes more frequent reporting of existing-worker use, without identifying which of the two responses accounts for it. It is not independent corroboration of the headcount-reduction result.

The 7.20-point difference is about 57 percent of the unadjusted headcount-reduction share of 12.59 percent among observations without training. This comparison conveys magnitude; it is not an adjusted relative-risk estimate.

## 5.3 Checks on the Conditional Training Association

Among observations with positive weights, the headcount-reduction coefficient is −6.71 points without weighting and −8.90 points with weighting. It is −6.70 in S3, which restricts prior interview timing, and −6.99 in S4, which holds the majority occupation constant. In all four specifications, both the joint test and the Holm-adjusted test for headcount reduction are significant at the 5 percent level (Table S4). The 95 percent confidence intervals for redeployment include zero in all four specifications (Table S2).

The headcount-reduction estimate ranges from −7.75 to −6.75 percentage points when establishments are omitted one at a time.

### 5.3.1 Functional Form

Fitted values fall outside the unit interval for at least one response in 24.91 percent of observations. The corresponding shares are 9.13 percent for headcount reduction and 15.96 percent for other responses. The penalized multinomial logit keeps fitted probabilities in range.

At $C = 0.1$, 1, and 10, the estimated differences for headcount reduction are −6.69, −7.30, and −7.37 percentage points. The simultaneous intervals lie below zero at all three settings, whereas the redeployment intervals include zero (Tables S3 and S5).

### 5.3.2 Training Beyond Statutory Requirements

Adding EQ1007 changes the multiskilling coefficient for headcount reduction from −7.20 to −7.16 points (95 percent confidence interval [−11.16, −3.16]). The EQ1007 coefficient is −0.42 points (95 percent confidence interval [−5.20, 4.36]). Table S7 reports the four-category estimates.

### 5.3.3 Inference and Omitted-Variable Sensitivity

The restricted wild cluster bootstrap gives a Holm-adjusted $p$-value of 0.0016 for headcount reduction (Table S9). In the omitted-variable calculation, equal partial $R^2$ values of 10.88 percent for training and reduction can move the P1 point estimate to zero. With cluster-pairs bootstrap uncertainty, the upper endpoint of the two-sided 95 percent percentile interval reaches zero at approximately 5.0 percent. At 4 percent, the bias-adjusted estimate is −4.65 points [−8.71, −0.65]; at 6 percent it is −3.34 [−7.35, 0.66] (Table S12). These are sensitivity scenarios within the selected sample, not estimates of how much confounding is actually present. Table S13 reports partial $R^2$ values for all observed control blocks as descriptive benchmarks.

For context, the largest observed control-block partial $R^2$ is 1.03 percent for training (industry) and 1.71 percent for reduction (majority occupation). The approximately 5 percent equal-strength threshold is roughly three to five times these values. This is a descriptive comparison, not a formal bound on omitted confounding; an omitted factor need not be weaker than the observed blocks.

### 5.3.4 Training Timing

Including outcome-wave training moves the prior-training coefficient from −7.20 to −2.69 points. The confidence interval for the latter estimate includes zero. The clustered standard error changes from 2.04 to 1.97 points, so the loss of significance reflects coefficient attenuation rather than an increase in that standard error. Among observations with prior training, 81.43 percent also record training in the outcome wave (Online Supplement, Section S5). Table S15 verifies the standard errors against independent calculations and reports ordinary OLS standard errors as a diagnostic.

In the smaller next-wave sample, the prior coefficient remains negative when both measures are included (Table S8). Tests of equality between the prior and comparison-wave coefficients yield $p = 0.280$ in the outcome-wave model and $p = 0.199$ in the next-wave model (Table S10). Differences in individual significance therefore do not establish that one training date matters more.

#### 5.3.5 Automation Share Changes

The automation-share category rises between waves in 10.08 percent of trained observations and 16.27 percent of untrained observations. It also falls less often in the trained group (13.53 versus 18.67 percent), indicating greater category stability in both directions. The P1-adjusted difference in category increases is −5.60 points [−9.86, −1.34]. Adding lower- and higher-category indicators to the headcount-reduction model leaves the training coefficient at −7.12 points [−11.26, −2.97] (Table S11). The observed category changes therefore do not account for the baseline association, while finer differences in automation scope remain unmeasured.

### 5.4 Reported Staffing Responses and Annual Changes in Direct Employment

Of the 107 observations reporting headcount reduction as the main response, 65 (60.75 percent) show an annual decline in direct employment. In the other 42 (39.25 percent), direct employment is unchanged or rises. An annual decline also appears in 41.02 percent of observations reporting that existing workers took charge of automated tasks and 44.83 percent of those reporting redeployment. Mean symmetric employment growth is −4.51 percent in the headcount reduction group, lower than in the other groups. Table 7 compares annual changes in direct employment across all four response categories.

**Table 7. Reported Staffing Responses and Annual Changes in Direct Employment**

| Response | Observations | Share with employment decline | Mean symmetric growth rate | Median symmetric growth rate |
| --- | --- | --- | --- | --- |
| Take charge of automated tasks | 590 | 41.02 | −0.66 | 0.00 |
| Redeployment to other tasks | 348 | 44.83 | 0.77 | 0.00 |
| Headcount reduction | 107 | 60.75 | −4.51 | −2.64 |
| Other | 39 | Suppressed | 0.21 | 0.00 |

*Note.* Shares and growth rates are in percent. The comparison uses year-end direct employment in the previous and current years as reported in the same survey. Detailed employment-change cells for the “other” category are suppressed to protect small cells and prevent back-calculation. Among the 107 observations reporting headcount reduction, direct employment fell in 65, was unchanged in 14, and rose in 28.

DQ2005 captures the main staffing response attributed to automation, while annual headcount reflects all hires and separations within the reporting unit. An establishment may reduce staffing in automated tasks while hiring elsewhere, or lose workers for reasons unrelated to automation. The survey does not track individual workers, so the data cannot distinguish among these explanations.

For all 1,084 observations, the change in direct employment equals hires minus separations. Because the figures come from the same survey, this is an internal consistency check. After excluding the public sector and selected reporting-scope exceptions, the share with an annual employment decline among observations reporting headcount reduction is similar, at 60.19 percent.

**Table 8. Prior Training and Actual Annual Employment Changes**

| Sample and outcome | Observations / establishments | Coefficient | Individual 95% interval | Holm p-value |
| --- | --- | --- | --- | --- |
| Main sample: employment decline | 1,084 / 563 | 0.57 | [−6.00, 7.14] | 1.0000 |
| Main sample: symmetric employment growth rate | 1,084 / 563 | 0.34 | [−1.51, 2.19] | 1.0000 |
| Reporting-scope restricted: employment decline | 969 / 510 | −0.96 | [−8.12, 6.20] | 1.0000 |
| Reporting-scope restricted: symmetric employment growth rate | 969 / 510 | 0.44 | [−1.59, 2.47] | 1.0000 |

*Note.* Coefficients are percentage-point differences in the probability of employment decline or in the symmetric growth rate. Holm adjustment covers both outcomes within each sample. The restriction uses outcome-year public-sector status and the ninth revision of the Korean Standard Industrial Classification (KSIC). It excludes public-sector establishments and those in two-digit KSIC codes 35–36 (electricity, gas, steam, and water supply) and 64–66 (finance and insurance). Two controls become constant and are omitted. See Section S3.

Table 8 reports prior-training coefficients of +0.57 percentage points for annual employment decline (95 percent confidence interval [−6.00, 7.14]) and +0.34 points for symmetric employment growth (95 percent confidence interval [−1.51, 2.19]). The restricted-scope estimates are also imprecise.

## 5.5 Exploratory Results on Other Organizational Practices

Adding prior employee voice influence leaves the training coefficient for headcount reduction similar, at −7.36 points. In a separate model replacing training with regular job rotation, the redeployment coefficient is +13.50 points, while the headcount-reduction estimate is uncertain. These exploratory models neither test coefficient differences between practices nor identify a mediating pathway. Table S2 reports all response categories.

# 6. Discussion and Limitations

## 6.1 Economic Interpretation

The central pattern is more frequent reporting of automation accompanied by existing-worker use among observations with prior multiskilling training. In the full linked sample, the adjusted difference for this joint report is +8.90 points, whereas the joint reduction difference is −0.27 points with an interval spanning zero. The lower reduction share within the automation sample describes a different denominator; it should not be generalized to fewer reduction reports across the full linked sample. Within P1, the combined existing-worker coefficient is exactly the negative of the reduction and other coefficients combined. It summarizes the same response mix and does not identify a worker-reallocation pathway.

One explanation is that multiskilling expands the tasks incumbent workers can perform, giving establishments more options when automation changes their work. Another explanation is that employers who favor internal careers both train more and rely less on headcount reduction. The association of next-wave training with earlier responses is compatible with this second explanation, but could also reflect subsequent adaptation. When the model includes both prior and next-wave training, the coefficient on prior training is larger in absolute value, but the test of the difference is inconclusive.

The outcome-wave comparison also changes the interpretation. Its inclusion attenuates the prior-training coefficient, so the baseline estimate should not be read as an independent contribution of earlier training. Yet outcome-wave training may continue earlier investments, form part of an adjustment pathway, or respond to automation and staffing decisions. It may also share respondents’ current reporting tendencies. Conditioning on it cannot distinguish these possibilities. The timing evidence therefore supports a discussion of competing explanations, rather than a causal ranking of training dates.

Automation scope remains a competing explanation: trained establishments may automate more frequently but in smaller increments. The category-change evidence does not isolate this mechanism. Trained observations have fewer increases and fewer decreases in automation-share categories, indicating greater stability rather than a clean measure of investment scale. Genuine variability, response noise, baseline category ceilings, and changes in the process denominator could produce this pattern. Substantial within-category investment may also leave the category unchanged. The similar training coefficient after adding category changes is informative but not decisive, especially because those changes are measured after prior training.

Reported staffing responses and net employment also answer different questions. Bessen et al. (2025) show in Dutch linked data that incumbent separations can increase even while automating firms grow. The WPS comparison likewise cautions against reading establishment-wide headcount as the fate of workers whose tasks were automated. The training association concerns the main response selected by respondents, not verified retention of individual workers or an estimated number of jobs protected.

## 6.2 Limitations of Identification and Generalization

First, training and unobserved demand, management practices, or automation plans may influence both automation reporting and staffing responses. The full linked sample avoids restricting the joint-outcome comparison to automation reports, but adjacent-wave linkage and complete covariates remain selection requirements. P1 additionally conditions on automation. The bootstrap and omitted-variable checks quantify uncertainty in that conditional association; they do not correct selection or establish robustness of the full-sample associations to confounding. Limited variation within establishments makes it difficult to separate the association with training from persistent differences in management practices.

Second, DQ2005 is a retrospective single-choice report. Multiple responses may occur together, and respondents may differ in how they summarize them. DQ2009 records training provision for the majority occupation rather than the skills or employment histories of affected workers. Holding the occupational label constant does not track the same people. These features limit conclusions about individual redeployment or retention.

Third, reduction reports are concentrated in 58 establishments, with only 18 trained observations reporting reduction. Sparse response cells contribute to out-of-range linear predictions and separation in the conventional multinomial logit. Penalization addresses numerical instability but introduces bias. Cluster resampling treats establishments as the resampling units and does not reconstruct the full survey design. The full-sample joint analysis, new contrasts, and sensitivity checks are exploratory. The separate five-state and four-response Holm adjustments do not control multiplicity across the study.

Fourth, the survey does not identify the technology, its first-adoption date, or the scale of the new investment. Coarse automation-share changes leave substantial scope for differences in the kind and intensity of automation. The results do not generalize to all small establishments or specifically to the adoption of generative AI. Worker-level training and mobility data linked to investment timing, scale, and demand would allow stronger tests of the competing explanations.

# 7. Conclusion

In the full linked WPS sample, prior multiskilling training is associated with more reports of additional automation accompanied by taking charge of automated tasks or redeployment. The adjusted difference is +8.90 percentage points. For automation accompanied by headcount reduction, the adjusted difference is −0.27 points, with a 95 percent interval of [−0.88, 0.34]. This distinction changes the interpretation of the lower reduction share observed among automation reports.

The conditional association is similar across weighting schemes and model specifications and after accounting for shifts across the survey’s automation-share categories. It weakens when the model includes training in the outcome wave. Persistent management practices and contemporaneous adjustment remain plausible explanations. Separately, the comparison with annual employment shows that a reported automation response and the establishment’s net headcount measure different aspects of adjustment.

The distinction between the two samples matters because establishments with prior training report automation more often. The lower conditional share of headcount reductions alone tells us little about job protection across the workforce. Linking the timing of training and automation investments to individual workers’ subsequent tasks and employment would help distinguish the role of training from employers’ broader staffing practices.

**Funding** The author received no specific funding for this research, authorship, or publication.

**Disclosure statement** The author reports no relevant financial or non-financial competing interests.

**Author contributions** Jiseon Heo contributed to conceptualization, methodology, data curation, formal analysis, validation, visualization, writing the original draft, and reviewing and editing the manuscript.

**Ethics statement** This study is a secondary analysis of establishment-level records from the Korea Labor Institute’s Workplace Panel Survey. The author did not recruit or contact survey participants for this study. The article and Online Supplement report aggregate results.

**Data availability statement** The underlying data are distributed by the Korea Labor Institute as the Workplace Panel Survey Waves 1–10 vertically integrated file (WPS_W10_V10). This study uses the 2015–2023 reference years and V1.91 survey documentation. Researchers may obtain the data through the Workplace Panel Survey data download service, subject to the provider’s access and use conditions. The author does not redistribute the microdata or establishment identifiers with this article. The Korea Labor Institute release notice lists the data files and documentation.
https://www.kli.re.kr/board.es?act=view&bid=0032&list_no=148136&mid=a60104000000

**Use of generative artificial intelligence** OpenAI Codex was used to assist with research planning, analysis code, diagnostic checks, literature searches and organization, English manuscript editing, and preprint preparation. The statistical estimates were computed locally from the survey records. Figure 1 is a scripted plot of the recorded estimates and confidence intervals. The author takes full responsibility for the content of this manuscript.

# Online Supplement

The 2015–2023 Korean Workplace Panel Survey provides 9,760 linked observations from 3,149 establishments. The conditional model (P1) uses 1,084 reports of automation from 563 establishments. Tables S1–S13 present the original analyses and diagnostics. Table S14 reports joint outcomes for the full sample, and Table S15 verifies standard errors in the timing models. This supplement includes only aggregate results, with no establishment identifiers or individual records.

## S1. Full Coefficients of the Conditional Model

Table S1 reports P1 estimates and clustered standard errors, both multiplied by 100. The controls are the same for all four responses. Coefficients on continuous variables correspond to one-unit changes in the covariates.

**Table S1. Full Coefficients and Standard Errors of the Conditional Model**

| Covariate | Take charge of automated tasks | Redeployment to other tasks | Headcount reduction | Other |
|---|---|---|---|---|
| Intercept | 62.95 (21.09) | 17.82 (21.53) | 13.00 (13.31) | 6.23 (6.72) |
| Prior multiskilling training | 3.76 (4.04) | 3.02 (3.93) | −7.20 (2.04) | 0.42 (1.31) |
| Prior size (log) | −0.36 (2.12) | 1.84 (2.01) | −1.66 (1.04) | 0.17 (0.70) |
| Prior age (transformed) | −2.67 (3.87) | 2.99 (3.81) | 0.97 (2.32) | −1.29 (1.40) |
| Prior public sector | 17.65 (8.90) | −17.72 (7.34) | 3.40 (5.00) | −3.33 (3.59) |
| Reference year 2019 | 1.92 (3.02) | −2.80 (2.70) | 1.32 (1.85) | −0.44 (1.28) |
| Reference year 2021 | −4.08 (3.77) | 1.26 (3.53) | 1.47 (2.27) | 1.36 (1.68) |
| Reference year 2023 | 2.25 (4.09) | −2.13 (3.79) | 1.83 (2.58) | −1.95 (1.42) |
| Industry: chemicals | 15.51 (8.20) | −14.45 (8.13) | −0.56 (5.69) | −0.50 (1.89) |
| Industry: metals, automobiles, and transport equipment | 16.97 (7.28) | −13.87 (7.27) | −4.34 (4.61) | 1.24 (1.95) |
| Industry: electrical, electronics, and precision | 12.06 (8.26) | −13.68 (8.21) | 0.21 (5.92) | 1.41 (2.71) |
| Industry: electricity, gas, and water | 38.35 (15.76) | −28.56 (16.00) | −8.50 (4.64) | −1.28 (1.50) |
| Industry: construction | 17.17 (14.31) | −16.35 (13.39) | −5.78 (5.43) | 4.95 (5.91) |
| Industry: personal services | 0.37 (9.33) | −6.93 (9.62) | 0.90 (6.44) | 5.67 (3.93) |
| Industry: distribution services | 17.58 (11.22) | −8.23 (11.69) | −10.36 (5.27) | 1.00 (2.17) |
| Industry: business services | 7.94 (9.38) | −16.10 (9.21) | 4.01 (6.51) | 4.14 (3.43) |
| Industry: social services | 12.17 (11.32) | −21.47 (10.14) | −0.71 (6.69) | 10.00 (6.68) |
| Organization: headquarters | −1.24 (5.43) | 4.05 (5.12) | 1.39 (3.05) | −4.20 (1.79) |
| Organization: branch | −8.76 (5.86) | 9.20 (5.66) | 1.68 (3.74) | −2.12 (2.49) |
| No union | −2.88 (5.37) | 2.72 (5.14) | 1.40 (3.31) | −1.25 (1.93) |
| Dormant union | 26.86 (10.05) | −16.37 (8.75) | −11.02 (3.90) | 0.53 (4.60) |
| Prior automation share, category 2 | −6.54 (8.43) | 5.09 (8.20) | 2.34 (4.76) | −0.89 (2.99) |
| Prior automation share, category 3 | −3.83 (7.71) | 0.89 (7.23) | 2.47 (4.78) | 0.47 (3.01) |
| Prior automation share, category 4 | 0.42 (8.01) | −2.83 (7.59) | 3.41 (4.68) | −1.00 (2.84) |
| Prior automation share, category 5 | 11.02 (7.90) | −11.05 (7.54) | −0.83 (4.67) | 0.86 (2.55) |
| Majority occupation: professional | 8.22 (12.34) | −3.92 (11.83) | −4.39 (9.43) | 0.10 (3.98) |
| Majority occupation: clerical | −10.43 (12.18) | 12.31 (12.27) | −5.55 (9.46) | 3.67 (4.03) |
| Majority occupation: service | −0.22 (13.09) | 1.70 (12.92) | 1.62 (10.97) | −3.10 (4.24) |
| Majority occupation: sales | 22.65 (13.89) | −18.07 (13.02) | −2.03 (12.24) | −2.55 (4.72) |
| Majority occupation: production | −12.48 (12.24) | 7.63 (12.50) | 3.28 (9.09) | 1.57 (2.98) |
| Majority occupation: elementary | −21.87 (13.30) | 8.65 (13.17) | 11.89 (10.73) | 1.33 (3.93) |

*Note.* Establishment-clustered standard errors in parentheses. Reference categories are 2017, light industry, single establishment, unionized, automation share below 20 percent, and managerial occupations; the reference for the public-sector indicator is non-public sector. Coefficients and standard errors are multiplied by 100. Automation share categories 2–5 correspond to 20 to under 40 percent, 40 to under 60 percent, 60 to under 80 percent, and 80–100 percent, respectively.

# S2. Full Sensitivity and Exploratory Results

Table S2 reports all four categories for the sensitivity and exploratory models. E1 adds employee voice influence to the training model; E2 replaces training with job rotation. These models do not directly compare coefficients across practices. Table S3 reports the penalized multinomial estimates, and Tables S4–S5 summarize the reduction response.

**Table S2. All Response Categories in the Sensitivity and Exploratory Models**

| Model | Response | Coefficient | Individual 95% interval | Raw p-value | Holm p-value |
| --- | --- | --- | --- | --- | --- |
| S1 | Take charge of automated tasks | 1.64 | [−6.42, 9.70] | 0.6898 | 1.0000 |
| S1 | Redeployment to other tasks | 4.61 | [−3.24, 12.46] | 0.2489 | 0.7466 |
| S1 | Headcount reduction | −6.71 | [−10.82, −2.61] | 0.0014 | 0.0056 |
| S1 | Other | 0.46 | [−2.18, 3.10] | 0.7329 | 1.0000 |
| S2 | Take charge of automated tasks | 2.20 | [−8.08, 12.48] | 0.6744 | 0.6744 |
| S2 | Redeployment to other tasks | 8.51 | [−1.73, 18.75] | 0.1030 | 0.3091 |
| S2 | Headcount reduction | −8.90 | [−14.62, −3.18] | 0.0024 | 0.0094 |
| S2 | Other | −1.81 | [−5.10, 1.47] | 0.2781 | 0.5562 |
| S3 | Take charge of automated tasks | 1.71 | [−6.87, 10.29] | 0.6957 | 1.0000 |
| S3 | Redeployment to other tasks | 5.20 | [−3.34, 13.73] | 0.2322 | 0.6965 |
| S3 | Headcount reduction | −6.70 | [−11.23, −2.17] | 0.0038 | 0.0152 |
| S3 | Other | −0.20 | [−3.26, 2.85] | 0.8957 | 1.0000 |
| S4 | Take charge of automated tasks | 6.20 | [−2.48, 14.88] | 0.1612 | 0.4835 |
| S4 | Redeployment to other tasks | 0.49 | [−8.16, 9.15] | 0.9110 | 1.0000 |
| S4 | Headcount reduction | −6.99 | [−11.46, −2.52] | 0.0023 | 0.0090 |
| S4 | Other | 0.30 | [−2.68, 3.27] | 0.8446 | 1.0000 |
| E1 | Take charge of automated tasks | 3.54 | [−4.37, 11.46] | 0.3799 | 1.0000 |
| E1 | Redeployment to other tasks | 3.46 | [−4.21, 11.13] | 0.3756 | 1.0000 |
| E1 | Headcount reduction | −7.36 | [−11.42, −3.30] | 0.0004 | 0.0016 |
| E1 | Other | 0.35 | [−2.24, 2.94] | 0.7889 | 1.0000 |
| E2 | Take charge of automated tasks | −8.53 | [−16.65, −0.41] | 0.0395 | 0.1186 |
| E2 | Redeployment to other tasks | 13.50 | [5.17, 21.83] | 0.0015 | 0.0062 |
| E2 | Headcount reduction | −2.70 | [−7.56, 2.16] | 0.2758 | 0.3024 |
| E2 | Other | −2.27 | [−5.37, 0.83] | 0.1512 | 0.3024 |
| E1 voice | Take charge of automated tasks | −5.06 | [−13.87, 3.76] | 0.2602 | 0.5184 |
| E1 voice | Redeployment to other tasks | 10.23 | [1.69, 18.76] | 0.0190 | 0.0759 |
| E1 voice | Headcount reduction | −3.55 | [−8.66, 1.56] | 0.1728 | 0.5184 |
| E1 voice | Other | −1.62 | [−3.99, 0.75] | 0.1796 | 0.5184 |

*Note.* Units are percentage points. E1 adds the prior-wave indicator of employee voice influence; E2 uses prior job rotation instead of training. E1 and E2 each have $N = 1,084$ and establishments = 563, and the joint $p$-values for training and rotation are 0.0056 and 0.0121, respectively. The joint $p$-value for the E1 voice indicator is 0.0581. Holm adjustment is applied within the four categories for each variable shown and does not correct for all exploratory comparisons.

## Table S3. All Response Categories from the Penalized Multinomial Logit

| C | Response | Probability difference | Individual 95% interval | Simultaneous 95% interval |
|---|---|---|---|---|
| 0.1 | Take charge of automated tasks | 3.76 | [−4.58, 11.30] | [−6.33, 13.85] |
| 0.1 | Redeployment to other tasks | 2.86 | [−4.02, 10.68] | [−6.50, 12.23] |
| 0.1 | Headcount reduction | −6.69 | [−10.62, −3.06] | [−11.46, −1.92] |
| 0.1 | Other | 0.06 | [−1.77, 1.95] | [−2.34, 2.47] |
| 1.0 | Take charge of automated tasks | 4.11 | [−4.62, 12.01] | [−6.43, 14.66] |
| 1.0 | Redeployment to other tasks | 3.13 | [−3.99, 11.27] | [−6.65, 12.90] |
| 1.0 | Headcount reduction | −7.30 | [−11.52, −3.26] | [−12.55, −2.06] |
| 1.0 | Other | 0.06 | [−2.23, 2.51] | [−3.00, 3.13] |
| 10.0 | Take charge of automated tasks | 4.16 | [−4.66, 12.06] | [−6.53, 14.85] |
| 10.0 | Redeployment to other tasks | 3.16 | [−4.03, 11.34] | [−6.74, 13.06] |
| 10.0 | Headcount reduction | −7.37 | [−11.67, −3.26] | [−12.72, −2.02] |
| 10.0 | Other | 0.05 | [−2.32, 2.57] | [−3.18, 3.27] |

*Note.* Units are percentage points. In all settings, the number of observations is 1,084, the number of establishments is 563, and there are 999 valid replications. Simultaneous intervals are computed within the four categories for each $C$.

## Table S4. Sensitivity of the Coefficient for Reported Headcount Reduction

| Model | Observations / establishments | Coefficient | Individual 95% interval | Holm p-value | Joint p-value |
|---|---|---|---|---|---|
| P1 Main model | 1,084 / 563 | −7.20 | [−11.22, −3.19] | 0.0018 | 0.0063 |
| S1 Positive weights, unweighted | 1,026 / 535 | −6.71 | [−10.82, −2.61] | 0.0056 | 0.0145 |
| S2 Positive weights, weighted | 1,026 / 535 | −8.90 | [−14.62, −3.18] | 0.0094 | 0.0105 |
| S3 Restricted prior interview timing | 854 / 483 | −6.70 | [−11.23, −2.17] | 0.0152 | 0.0341 |
| S4 Same majority occupation | 872 / 472 | −6.99 | [−11.46, −2.52] | 0.0090 | 0.0202 |

*Note.* Coefficients and intervals are in percentage points. S1 and S2 use the same 1,026 observations. S3 is the sample whose prior interview preceded the start of the outcome reference year; S4 is the sample whose majority occupation is the same in the prior and current waves. Holm adjustment is applied to the four response categories within each model. Results for all categories are presented in Table S2.

## Table S5. Headcount Reduction Contrasts from the Penalized Multinomial Logit

| C | Probability difference | Individual 95% interval | Simultaneous 95% interval (four categories) | Valid replications |
|---|---|---|---|---|
| 0.1 | −6.69 | [−10.62, −3.06] | [−11.46, −1.92] | 999/999 |
| 1.0 | −7.30 | [−11.52, −3.26] | [−12.55, −2.06] | 999/999 |
| 10.0 | −7.37 | [−11.67, −3.26] | [−12.72, −2.02] | 999/999 |

*Note.* Probability differences and intervals are in percentage points and are averages of the differences in predicted probabilities obtained by setting prior training to 1 and to 0. For each $C$, the same main sample and covariates are used and establishments are resampled with replacement. Simultaneous intervals cover the four categories within each $C$ and do not correct for penalization bias.

## S3. Estimation and Replication Details

The conditional P1 model uses 31 columns, including the intercept. The joint test of the training coefficients is performed using the cross-equation cluster covariance, and category-specific $t$ tests use degrees of freedom equal to the number of establishments minus one. Cross-sectional weights were normalized to have a mean of one within each estimation. The regression controls use the prior wave’s industry code (IND9) from the ninth revision of the Korean Standard Industrial Classification (KSIC). The 10 WPS groups are light industry; chemicals; metals, automobiles, and transport equipment; electrical, electronics, and precision; electricity, gas, and water; construction; personal services; distribution services; business services; and social services.

The $L_2$ multinomial logit uses a symmetric parameterization of the four categories and unpenalized intercepts. The objective function is the negative log-likelihood plus the sum of squared slope coefficients divided by $2C$. All non-intercept variables, including binary indicators, are standardized using the main-sample means and population standard deviations, and this transformation is held fixed in the bootstrap. The 563 establishments are resampled with replacement, retaining each establishment’s full history, and the sum of the resampling frequency weights is normalized to the original number of observations to preserve the relative scale of the penalty. In each replication, the predicted-probability contrast is averaged over the covariate distribution of that bootstrap sample.

The bootstrap random seed is 20261106, and the same draws are used for all three penalty settings. Individual intervals are percentile intervals, and simultaneous intervals are based on the distribution of the maximum across categories of the centered, standardized deviations. All 999 replications were valid at each penalty setting. No draws were replaced. The simultaneous intervals cover all four categories within each setting. They do not account for the choice of penalty or for comparisons across specifications.

For the employment comparison in Table 8, I exclude observations in the public sector or in two-digit KSIC codes 35–36 (electricity, gas, steam, and water supply) and 64–66 (finance and insurance) in the outcome year. Codes 35–36 form WPS group 5. Codes 64–66 are part of business services (group 9). Other industries in group 9 remain eligible. The restricted sample contains 969 observations from 510 establishments. I omit two controls that become constant. Table 7 suppresses small cells and complementary cells to prevent back-calculation. No establishment identifiers or individual records were exported during analysis or table preparation.

## S4. Supplementary Comparisons

**Table S6. Joint Distribution of Additional Automation and Staffing Responses**

| Additional automation and main staffing response | No prior multiskilling (N = 7,852) | Prior multiskilling (N = 1,908) |
| --- | --- | --- |
| No additional automation reported | 7,145 (91.00%) | 1,531 (80.24%) |
| Additional automation: Take charge of automated tasks | 375 (4.78%) | 215 (11.27%) |
| Additional automation: Redeployment to other tasks | 219 (2.79%) | 129 (6.76%) |
| Additional automation: Headcount reduction | 89 (1.13%) | 18 (0.94%) |
| Additional automation: Other | 24 (0.31%) | 15 (0.79%) |

*Note.* Unweighted counts and column percentages. The denominator is all observations in the respective training group. DQ2005 is not asked when DQ2004 is no. The joint frequencies do not measure the incidence of layoffs or retention in the broader sample. For example, the denominators for headcount reduction conditional on additional automation are 707 and 377, rather than 7,852 and 1,908.

**Table S7. Prior Training Indicators and Main Staffing Responses**

| Model and predictor | Response | Coefficient (pp) | SE (pp) | 95% confidence interval (pp) | Raw p-value | Holm p-value |
| --- | --- | --- | --- | --- | --- | --- |
| P1: multiskilling | Take charge of automated tasks | 3.76 | 4.04 | [−4.17, 11.69] | 0.3517 | 1.0000 |
| P1: multiskilling | Redeployment to other tasks | 3.02 | 3.93 | [−4.71, 10.74] | 0.4434 | 1.0000 |
| P1: multiskilling | Headcount reduction | −7.20 | 2.04 | [−11.22, −3.19] | 0.0005 | 0.0018 |
| P1: multiskilling | Other | 0.42 | 1.31 | [−2.14, 2.99] | 0.7460 | 1.0000 |
| Augmented: multiskilling | Take charge of automated tasks | 3.94 | 4.05 | [−4.02, 11.89] | 0.3316 | 0.9947 |
| Augmented: multiskilling | Redeployment to other tasks | 3.04 | 3.93 | [−4.68, 10.77] | 0.4394 | 0.9947 |
| Augmented: multiskilling | Headcount reduction | −7.16 | 2.04 | [−11.16, −3.16] | 0.0005 | 0.0019 |
| Augmented: multiskilling | Other | 0.18 | 1.29 | [−2.35, 2.72] | 0.8863 | 0.9947 |
| Augmented: EQ1007 | Take charge of automated tasks | −1.80 | 4.16 | [−9.97, 6.37] | 0.6654 | 1.0000 |
| Augmented: EQ1007 | Redeployment to other tasks | −0.26 | 4.04 | [−8.20, 7.67] | 0.9483 | 1.0000 |
| Augmented: EQ1007 | Headcount reduction | −0.42 | 2.44 | [−5.20, 4.36] | 0.8632 | 1.0000 |
| Augmented: EQ1007 | Other | 2.48 | 1.24 | [0.05, 4.91] | 0.0453 | 0.1813 |

*Note.* The augmented model adds training beyond statutory requirements (EQ1007) to P1. Both models use the same 1,084 observations (563 establishments). The $2 \times 2$ counts for DQ2009 (rows: no, yes) and EQ1007 (columns: no, yes) are [269, 438] and [81, 296]. CR1 inference clusters by establishment, with individual $t$ intervals using 562 degrees of freedom and Holm adjustment within the four outcomes for each predictor. The joint $F(3, 562)$ tests give $p$-values of 0.0063 for P1 multiskilling, 0.0065 for augmented-model multiskilling, and 0.2560 for augmented-model EQ1007. No test of coefficient equality between indicators was performed.

## S5. Post-Result Diagnostics

The original P1 sample, outcomes, and covariates are unchanged. The bootstrap and omitted-variable calculations address inference and sensitivity within the conditional sample, respectively.

All 1,209 additional-automation observations have a valid DQ2005 response. The 125 excluded observations lack a same-establishment observation exactly two reference years earlier; the matched additional-automation observations meet the P1 covariate requirements.

The timing comparisons use valid DQ2009 responses in the outcome wave or exactly two reference years later, where observed. Within each timing sample, P1 is compared with a specification replacing prior training and a specification including both measures. These comparisons have establishment-clustered CR1 intervals. Training may persist across waves and may change in response to automation or staffing.

**Table S8. Timing Comparisons for Reported Headcount Reduction**

| Comparison wave | Obs. / estab. | Specification | Coefficient on | Estimate [95% CI], pp |
| --- | --- | --- | --- | --- |
| Outcome wave (t) | 1,084 / 563 | Prior only | Prior training | −7.20 [−11.22, −3.19] |
| Outcome wave (t) | 1,084 / 563 | Comparison only | Comparison training | −8.47 [−12.99, −3.95] |
| Outcome wave (t) | 1,084 / 563 | Both | Prior training | −2.69 [−6.56, 1.18] |
| Outcome wave (t) | 1,084 / 563 | Both | Comparison training | −6.70 [−11.55, −1.85] |
| Next wave (t + 2) | 750 / 466 | Prior only | Prior training | −8.12 [−12.42, −3.83] |
| Next wave (t + 2) | 750 / 466 | Comparison only | Comparison training | −5.76 [−10.60, −0.93] |
| Next wave (t + 2) | 750 / 466 | Both | Prior training | −7.08 [−11.43, −2.74] |
| Next wave (t + 2) | 750 / 466 | Both | Comparison training | −2.18 [−7.13, 2.77] |

*Note.* Each panel uses a fixed sample. Next-wave comparisons cover outcome years 2017, 2019, and 2021. Intervals are individual and unadjusted for multiple comparisons. These are timing diagnostics, not negative controls with a known null. Direct within-model coefficient-difference tests appear in Table S10.

In the 1,084-observation P1 sample, 307 of 377 observations with prior training also report outcome-wave training (81.43 percent), compared with 91 of 707 without prior training (12.87 percent). The raw correlation between the two indicators is 0.677. These are unweighted establishment-year transition counts in the selected sample, not population persistence estimates or training histories of individual workers.

The prior-training coefficient changes from −7.20 to −2.69 pp when outcome-wave training is included, while its clustered standard error changes from 2.04 to 1.97 pp. Thus, the loss of significance does not arise from an increase in that standard error. Persistence shows overlap between the indicators but does not determine why the coefficient attenuates or establish the power of the coefficient-difference test. Table S15 reports ordinary OLS and CR1 standard errors and independent verification of the latter.

The omitted-variable sensitivity calculations appear below, with cluster-pairs bootstrap intervals in Table S12 and all observed control-block benchmarks in Table S13. They concern the P1 headcount-reduction coefficient within the linked automation sample.

For each of the four P1 outcomes, I impose a zero training coefficient, multiply the restricted residuals by a common Rademacher weight within each establishment, and refit the unrestricted model. The two-sided $p$-values compare absolute CR1-studentized statistics using 9,999 draws (seed 20261110) and the finite-draw correction (exceedances plus one) / (draws plus one). The same weights are used across outcomes; Holm adjustment covers the four category tests.

**Table S9. Wild Cluster Bootstrap Inference for P1**

| Main staffing response | Bootstrap p-value | Holm-adjusted p-value |
| --- | --- | --- |
| Take charge of automated tasks | 0.3619 | 1.0000 |
| Redeployment to other tasks | 0.4505 | 1.0000 |
| Headcount reduction | 0.0004 | 0.0016 |
| Other | 0.7467 | 1.0000 |

*Note.* 1,084 observations, 563 establishments, 232 with at least one trained observation, 58 with at least one reduction report. The bootstrap category tests supplement the original P1 joint test and CR1 intervals.

## S5.1 Combined Response and Timing Contrasts

**Table S10. Exploratory Combined Response and Timing Contrasts**

| Contrast | Obs. / estab. | Estimate (pp) | 95% CI (pp) | p-value |
| --- | --- | --- | --- | --- |
| Take charge + redeployment | 1,084 / 563 | 6.78 | [2.07, 11.49] | 0.0048 |
| Prior minus outcome-wave training | 1,084 / 563 | 4.01 | [−3.28, 11.30] | 0.2804 |
| Prior minus next-wave training | 750 / 466 | −4.90 | [−12.40, 2.59] | 0.1989 |

*Note.* The combined contrast sums the P1 coefficients for taking charge of automated tasks and redeployment, including their covariance; a binary-response regression gives the same estimate and variance. By the adding-up constraint, this coefficient is exactly the negative of the reduction and other coefficients combined. It summarizes the same response distribution rather than providing independent corroboration. Timing contrasts subtract the comparison-wave coefficient from the prior coefficient in each joint model. CR1 covariance clusters by establishment. These individual exploratory tests are outside the original four-category Holm family and do not establish equivalence when insignificant.

## S5.2 Changes in Automation Share

DQ2003 measures the share of the main production or service process that is automated in five categories: below 20 percent, 20 to under 40, 40 to under 60, 60 to under 80, and 80 percent or more. All 1,084 P1 observations have valid current and prior categories. The comparison spans two survey reference years and records a stock-category change. A higher category is not an investment amount; no change does not imply zero investment. Both ceiling effects and changes in the process denominator can affect category movement.

**Table S11. Automation Share Category Changes by Prior Training**

| Group | Obs. | Lower (%) | Same (%) | Higher (%) |
| --- | --- | --- | --- | --- |
| No prior training | 707 | 18.67 | 65.06 | 16.27 |
| Prior training | 377 | 13.53 | 76.39 | 10.08 |

*Note.* Unweighted proportions within the P1 training groups. Any category change occurs in 23.61% of trained observations and 34.94% of untrained observations; both increases and decreases are less frequent in the trained group. This pattern indicates greater category stability, without separating actual investment differences from reporting variability. The P1-adjusted difference in the probability of moving to a higher category is −5.60 pp [−9.86, −1.34]. Adding lower- and higher-category indicators (with an unchanged category as the reference) to the P1 headcount-reduction equation gives −7.12 pp [−11.26, −2.97] for training. Both intervals use establishment-clustered CR1 covariance. Category changes are measured after prior training; this diagnostic is not a causal adjustment for automation intensity.

## S5.3 Cluster-Bootstrap Sensitivity to Omitted Variables

Let $D$ denote prior training, $Y$ the headcount-reduction indicator, and $X$ the P1 controls. The sensitivity parameters are $r_D = R^2(D, Z \mid X)$ and $r_Y = R^2(Y, Z \mid D, X)$ for an omitted factor $Z$. Let $b$ denote the estimated training coefficient. When $r_D = r_Y = r$, the bias adjustment that offsets the negative estimate gives

$$b(r) = b + \sqrt{(\mathrm{SSR}_Y / \mathrm{SSR}_D)} \times r / \sqrt{(1 - r)}.$$

$\mathrm{SSR}_Y$ is the residual sum of squares from regressing $Y$ on $D$ and $X$. $\mathrm{SSR}_D$ is the corresponding quantity from regressing $D$ on $X$. This is the partial-$R^2$ omitted-variable formula of Cinelli and Hazlett (2020), applied to a linear projection. It does not impose a causal interpretation on the selected-sample coefficient.

I draw 563 establishments with replacement in each of 9,999 replications (seed 2026111002), retaining each selected establishment’s entire history and its sampling multiplicity. The coefficient and both residual sums of squares are recomputed in each replication. At each fixed $r$, the 2.5th and 97.5th percentiles of $\mathrm{b}(r)$ give a pointwise two-sided interval. The numerical threshold is the smallest $r$ for which its upper endpoint reaches zero. This cluster-pairs procedure is distinct from the null-imposing wild bootstrap in Table S9.

All draws retain an estimable training coefficient. Four draws have a rank-deficient control matrix because of the sampled design; a Moore–Penrose inverse retains the fixed columns, and training estimability is verified in every draw. Explicit row-duplication fits confirm the moment-based calculation in five selected replications. No draws are discarded or replaced.

**Table S12. Headcount-Reduction Sensitivity with Cluster-Pairs Bootstrap Intervals**

| Equal partial $R^2$ (%) | Adjusted coefficient (pp) | 95% percentile interval (pp) |
| --- | --- | --- |
| 0.00 | −7.20 | [−11.39, −3.11] |
| 2.00 | −5.94 | [−10.06, −1.90] |
| 4.00 | −4.65 | [−8.71, −0.65] |
| 5.00 | −4.00 | [−8.03, −0.01] |
| 6.00 | −3.34 | [−7.35, 0.66] |
| 8.00 | −1.99 | [−5.95, 1.98] |
| 10.00 | −0.62 | [−4.54, 3.36] |
| 10.88 | 0.00 | [−3.91, 3.97] |

*Note.* The omitted factor acts in the direction that offsets the negative training coefficient. Intervals are pointwise and not adjusted across sensitivity values or outcomes. The point-estimate robustness value is 10.88%; the cluster-percentile upper endpoint reaches zero at 5.01%. The two halves of the bootstrap draws give 4.98% and 5.05%, so the uncertainty threshold is best read as approximately 5%, not a sharp boundary.

At $r = 0$ the percentile interval differs slightly from the main CR1 interval because the inference methods differ. Around $r = 5$ percent the upper endpoint is essentially zero; whether rounding places it just above or below zero has no substantive meaning. The point-estimate and interval thresholds answer different questions. Neither measures the probability that the association is causal or corrects selection into automation reporting, adjacent-wave linkage, reverse causality, or response measurement.

**Table S13. Descriptive Partial $R^2$ Benchmarks for All P1 Control Blocks**

| Control block | Training partial $R^2$ (%) | Reduction partial $R^2$ (%) |
| --- | --- | --- |
| Prior automation share | 0.691 | 0.310 |
| Industry | 1.027 | 1.143 |
| Log size | 0.443 | 0.302 |
| Union status | 0.143 | 0.355 |
| Log age plus one | 0.002 | 0.029 |
| Public sector | 0.284 | 0.055 |
| Organizational type | 0.323 | 0.049 |
| Majority occupation | 0.495 | 1.705 |
| Outcome year | 0.134 | 0.058 |

*Note.* Each block is removed in turn. The training comparison conditions on the remaining controls; the outcome comparison also conditions on training. These observed partial $R^2$ values describe scale and are not formal bounds on omitted factors. Comparing the equal-strength threshold with these values is descriptive; it does not imply that every omitted factor must be three to five times stronger than the observed controls, or rule out unequal-strength confounding. No assumption is made that an omitted factor must be weaker than an observed block.

## S6. Joint Reporting Outcomes in the Full Linked Sample

The sample, prior covariate definitions, and outcome-year indicators match the broader additional-automation comparison. Five mutually exclusive states exhaust the 9,760 observations: no additional automation, and automation with each DQ2005 response. The DQ2005 skip for no automation defines the no-automation state; it is not imputed as a staffing response. Each other state indicator is zero outside its joint report. This coding does not classify unobserved layoffs or retention. Table S14 gives raw and adjusted training differences; the combined existing-worker and any-automation summaries in Table 5 are overlapping functions of these states.

**Table S14. Training Differences in the Five Joint Reporting States**

| Joint reporting state | Raw difference [95% CI] | Adjusted difference [95% CI] | Raw p (adjusted model) | Holm p (five states) |
| --- | --- | --- | --- | --- |
| No additional automation | −10.75 [−13.30, −8.21] | −9.06 [−11.54, −6.58] | <0.001 | <0.001 |
| Automation + take charge of automated tasks | +6.49 [4.43, 8.55] | +5.29 [3.26, 7.32] | <0.001 | <0.001 |
| Automation + redeployment | +3.97 [2.35, 5.59] | +3.61 [2.02, 5.19] | <0.001 | <0.001 |
| Automation + headcount reduction | −0.19 [−0.82, 0.44] | −0.27 [−0.88, 0.34] | 0.393 | 0.393 |
| Automation + other response | +0.48 [0.03, 0.93] | +0.43 [−0.02, 0.89] | 0.064 | 0.127 |

*Note.* Differences and intervals are in percentage points, comparing prior training with no training. $N = 9{,}760$; establishments = 3,149. Raw models include an intercept and training; adjusted models add the P1 prior covariates and outcome-year indicators (31 columns including the intercept). CR1 covariance clusters by establishment; individual $t$ intervals use 3,148 degrees of freedom. The last two columns report unadjusted and five-state Holm-adjusted $p$-values for the adjusted models. This is a separate exploratory family, not study-wide multiplicity control. State coefficients sum to zero before rounding. Counts appear in Table S6; rates computed from summed counts may differ from sums of rounded percentages.

## S7. Verification of Timing-Model Standard Errors

All four rows of Table S15 use the same 1,084 observations from 563 establishments and the P1 prior controls. Single-training models have 31 columns; the joint model has 32. A direct least-squares fit and an explicit cluster-sandwich calculation reproduce the software’s CR1 covariance, as does a scalar Frisch–Waugh–Lovell calculation for each training coefficient. Maximum absolute covariance differences are below $10^{-11}$. Ordinary homoskedastic OLS standard errors are shown only to diagnose the design change; CR1 remains the reported inferential basis for these binary repeated observations.

**Table S15. Ordinary and Clustered Standard Errors in the Timing Models**

| Specification | Coefficient on | Estimate | Ordinary OLS SE | CR1 SE |
| --- | --- | --- | --- | --- |
| Prior only | Prior training | −7.20 | 1.93 | 2.04 |
| Outcome wave only | Outcome-wave training | −8.47 | 1.90 | 2.30 |
| Both training measures | Prior training | −2.69 | 2.57 | 1.97 |
| Both training measures | Outcome-wave training | −6.70 | 2.54 | 2.47 |

*Note.* Estimates and standard errors are in percentage points. CR1 applies the correction $G/(G - 1) \times (\mathrm{N} - 1)/(\mathrm{N} - \mathrm{K})$, with $G = 563$. Table S8 reports the CR1 confidence intervals. The two joint-model rows are coefficients from one regression, not separate specifications.

Adding outcome-wave training raises the ordinary standard error of prior training from 1.93 to 2.57 points, as expected from the design overlap, while its CR1 standard error falls from 2.04 to 1.97. The training correlation is 0.677 before controls and 0.666 after partialling out the P1 controls. The clustered variance of the training coefficient also depends on the sum, within each establishment, of products of the residualized regressor and the regression residual. This sum changes with the model. The correlation between the two predictors alone does not determine the direction of the change. The clustered standard error can therefore fall even as the ordinary standard error rises. This comparison cannot explain why the coefficient shrinks or distinguish persistent practices from contemporaneous responses.

## Sensitivity References